\documentclass[aps,prl,twocolumn,superscriptaddress,floatfix,nofootinbib]{revtex4-2}
\usepackage{amsmath,amssymb}
\usepackage{graphicx}
\usepackage[colorlinks=true,allcolors=blue]{hyperref}
\begin{document}

\title{Priority queue of trapped atoms}

\author{Alexei Vazquez}
\email{alexei@nodeslinks.com}
\affiliation{Nodes \& Links Ltd, Salisbury House, Station Road, Cambridge, CB1 2LA, UK}

\begin{abstract}
A power law of waiting times is often taken as the signature of one mechanism. We show that one physical system, an array of optical traps that hold single atoms, has the inverse-time law by two mechanisms. With constant depths, each atom escapes at a rate set by its trap. When all depths are lowered together, the atom in the shallowest trap leaves first, as in a priority queue. Exact solutions and a simulated experiment give the same law for both. The number of atoms and the depths separate them. A shared law does not imply a shared mechanism.
\end{abstract}

\maketitle

The time between the arrival and the execution of a task has a heavy-tailed distribution in many human activities, $P(\tau)\sim\tau^{-\alpha}$, often with $\alpha=1$ up to a cutoff \cite{barabasi2005,vazquez2006}. Barab\'asi proposed that this law results from a decision: people keep a list of tasks and execute first the task with the highest priority \cite{barabasi2005}. The exact solution of this priority queue gives $\alpha=1$ \cite{vazquez2005}. Other priority queues give exponents $3/2$ and $5/2$ \cite{grinstein2006}. Event rates that change in time are an alternative explanation \cite{malmgren2008}.

M{\o}ller \textit{et al.}\ \cite{moller2026} recently found $\alpha\approx1$ in a physical system, for the times between passages of diffusing molecules under the tip of a scanning tunneling microscope. They attributed this apparent scaling, limited in time, to heterogeneous hopping rates and not to scale invariance. They found agreement between a Poisson process of random rate and the interevent times of e-mail users selected for having $\alpha$ closest to one, and concluded that priorities are not required in human dynamics either. Molecules have no list of tasks, and the absence of priorities in their diffusion is expected. Can a mechanism identified in one system be generalized to another because both exhibit the same law?

We address this question with one array of trapped atoms operated in two ways, with independent escape and with priorities. Both yield $\alpha=1$, but they belong to different classes of dynamics. In one class the waiting time of an atom is set by its own trap. In the other it is set by the other atoms.

\begin{figure}
\includegraphics[width=\columnwidth]{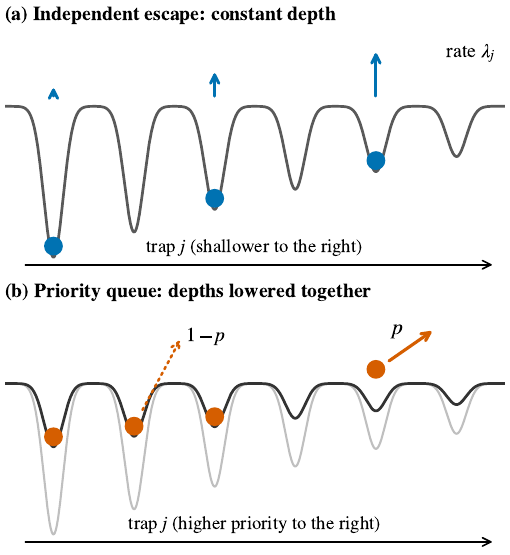}
\caption{One array of traps operated in two ways. (a) Independent escape: the depths are constant and each atom escapes at a rate $\lambda_j$ set by its own trap. (b) Priority queue: the depths (gray) are lowered by a common factor (black) until one atom is released, with probability $p$. The atom in the shallowest occupied trap leaves first. With probability $1-p$ a random atom is lost instead by a collision. A new atom then lands in a random empty trap.}
\label{fig:model}
\end{figure}

\begin{figure*}
\includegraphics[width=\textwidth]{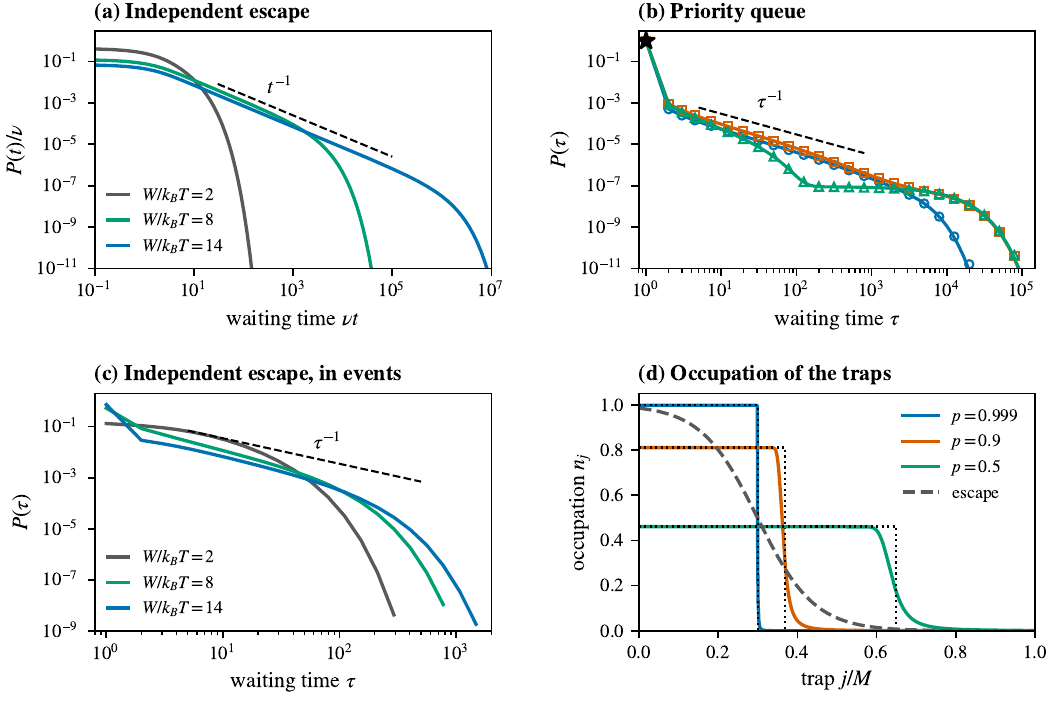}
\caption{Same law, different mechanisms. (a) Waiting-time distribution for independent escape in laboratory time, Eq.~(\ref{eq:trap}), for three widths $W$ of the distribution of depths. (b) Waiting-time distribution of the priority queue with $p=0.999$. Lines are exact results and symbols are simulations, for $(L,M)=(2,1000)$ $\bigcirc$, $(10,1000)$ $\square$ and $(10,30)$ $\triangle$. For $L=1$ all waiting times equal one cycle ($\bigstar$). (c) Simulations of independent escape with each escaped atom replaced at once, with time counted in escape events, for $L=10$ and $M=1000$. (d) Occupation of the traps with $M=1000$ and $L=300$. Solid lines are the exact solution of the queue and dotted lines the step of Eq.~(\ref{eq:step}). The dashed line is independent escape with $W/k_BT=14$, Eq.~(\ref{eq:fermi}).}
\label{fig:results}
\end{figure*}

\textit{Independent escape.---}Consider an array of $M$ optical tweezers, focused laser beams that hold at most one atom each, with unequal depths [Fig.~\ref{fig:model}(a)]. An atom at temperature $T$ in a trap of depth $U$ escapes by thermal activation at a rate $\lambda=\nu e^{-(U-U_{\min})/k_BT}$, where $k_B$ is the Boltzmann constant, $U_{\min}$ the smallest depth and $\nu$ the rate at that depth. If the depths are uniform in an interval of width $W$ and the atoms are loaded in random traps, the distribution of rates is proportional to $1/\lambda$, and the waiting time $t$ until escape, averaged over loadings, has the distribution
\begin{equation}
P(t)=\frac{k_BT}{W}\,\frac{e^{-\nu t\,e^{-W/k_BT}}-e^{-\nu t}}{t}\ .
\label{eq:trap}
\end{equation}
Thus $P(t)\sim t^{-1}$ for $1\ll\nu t\ll e^{W/k_BT}$ [Fig.~\ref{fig:results}(a)]. This is the known mechanism of trap models \cite{bouchaud1992}, and the counterpart of the heterogeneous rates of Ref.~\cite{moller2026}.

\textit{Priority queue.---}A queue requires a fixed number of atoms and an exit shared by all of them. We number the traps $j=1,\dots,M$ from the deepest to the shallowest. Each cycle starts with $L-1$ atoms [Fig.~\ref{fig:model}(b)]. A dilute stream of cold atoms falls on the array until an image shows the arrival of one atom, which lands in a random trap. The stream is then closed, and all depths are lowered by a common factor until one atom is released, ideally the one in the shallowest occupied trap, and restored. Two processes remove a random atom instead. Each atom can be lost by a collision with the background gas, at a rate $\gamma$ nearly independent of the depth. For Rb atoms and hydrogen gas it changes by $3\%$ between traps of $0.1$ and $1$~mK \cite{stewart2022}. An atom that lands in an occupied trap is expelled together with its occupant by collisions induced by the cooling light \cite{schlosser2001}. The depths are lowered only if the array holds $L$ atoms. The atom in the shallowest occupied trap is thus selected with probability $p$ and a random atom with probability $1-p\simeq L\gamma T_c+L/M$, where $T_c$ is the duration of the cycle and $L\ll M$. In the ideal queue, solved next, one atom is loaded in a random empty trap and one is removed in every cycle. The atoms are the tasks and the position $j$ is their priority. The waiting time $\tau$ is the number of cycles that an atom remains in its trap, including the loading cycle.

For $L=2$ one atom remains between cycles. Let $q=(1-p)/2$ and let $r_j$ be the probability that this atom is in trap $j$. It is removed in the next cycle with probability $\lambda_j=q+p(j-1)/(M-1)$. The stationary balance between removals and arrivals gives
\begin{equation}
r_j=\frac{Mq(1-q)}{b_j\,b_{j+1}}\ ,\quad b_j=Mq+(j-1)p\ ,
\label{eq:rz}
\end{equation}
and
\begin{equation}
P(\tau)=\sum_{j=1}^{M} r_j\lambda_j^2\,(1-\lambda_j)^{\tau-2}\ ,\quad \tau\geq2\ .
\label{eq:array}
\end{equation}
For $M\to\infty$ we recover the exact solution of the priority queue model \cite{vazquez2005}, which can be written as
\begin{equation}
P(\tau)=\int_q^{1-q}\! d\lambda\,f(\lambda)\,\lambda(1-\lambda)^{\tau-2}\ ,\quad f(\lambda)=\frac{1-p^2}{4p\,\lambda}\ .
\label{eq:mixture}
\end{equation}
When $p\to1$, $P(\tau)\sim\tau^{-1}$ up to a cutoff of order $2/(1-p)$.

The solution extends to any $L$. Let $N_k$ be the number of atoms in the $k$ deepest traps at the start of a cycle, and $m=M-L+1$ the number of empty traps. In one cycle $N_k$ changes by at most one, with probabilities
\begin{align}
N_k\to N_k+1&:\ \frac{k-N_k}{m}\left[p+(1-p)\frac{L-N_k-1}{L}\right]\ ,\nonumber\\
N_k\to N_k-1&:\ \frac{m-k+N_k}{m}\,(1-p)\frac{N_k}{L}\ ,
\label{eq:chain}
\end{align}
where the first applies for $N_k<L-1$. The stationary distribution of this birth-death chain gives the occupation of the traps, $n_j=\langle N_j\rangle-\langle N_{j-1}\rangle$. $P(\tau)$ follows from the analogous chain for the number of atoms in traps deeper than that of a given atom, which is released by the lowering of the depths when all the others are in deeper traps. Similar equations give the distribution of priorities in the original model \cite{anteneodo2009}. The results agree with simulations [Fig.~\ref{fig:results}(b)]. The code for all calculations is available \cite{code}.

Equation~(\ref{eq:mixture}) is a mixture of processes with constant removal probability $\lambda$ and weight $f(\lambda)\propto1/\lambda$. Any inverse-time law that is a mixture of exponentials has this weight. The mechanisms differ in its origin. Under independent escape it is an input, set by the depths of the traps. In the queue it is generated by the dynamics: the cycles are identical and $\lambda_j$ is linear in $j$. Heterogeneous rates are therefore not an alternative to priorities, because priorities can generate them. The agreement of e-mail data with a Poisson process of random rate \cite{moller2026} shows that such rates are a sufficient description of the interevent times. It does not exclude priorities as their origin.

The two laws also differ in amplitude. For $L=2$ the fraction of atoms with $\tau\geq2$ is $[(1-p^2)/4p]\ln[(1+p)/(1-p)]$, which vanishes when $p\to1$. The range of the law grows as its weight decreases. Under independent escape the whole distribution is broad.

The competition between atoms is explicit when $p\to1$. The $L-1$ deepest traps are filled, and a loaded atom is removed in the same cycle, $\tau=1$. Rarely, a random removal empties one of the deepest traps. The next loaded atom then remains, until an atom loaded in a deeper trap takes its place. The depth of the remaining atom increases through a sequence of records, as in the mapping of the queue to invasion percolation \cite{gabrielli2007}. A trap $i$ positions above the empty one is visited with probability close to $1/i$ and vacated at a rate proportional to $i$, which gives $P(\tau)\sim\tau^{-1}$. The law extends up to the smaller of $m$, the number of empty traps, and $L/(1-p)$, set by the random removals. When they are well separated, the atoms in the deepest traps produce a plateau in between [Fig.~\ref{fig:results}(b), $M=30$].

\textit{Distinguishing the mechanisms.---}The number of atoms separates the two mechanisms in laboratory time. Under independent escape at low filling $P(t)$ does not depend on $L$, and the law is observed with a single atom, averaged over loadings. The simulations of Ref.~\cite{moller2026} have this property: $\alpha\approx1$ is obtained with one molecule. In the queue a single atom is removed in every cycle, and the law disappears. In general, one atom enters and one leaves per cycle, and Little's law \cite{little1961} gives
\begin{equation}
\langle\tau\rangle=L
\label{eq:little}
\end{equation}
for any $p<1$. The mean waiting time in the queue is $L$ cycles, whereas under independent escape it does not depend on $L$.

The contrast requires the laboratory clock. Let each escaped atom be replaced at once and let time be counted in escape events. The next atom to escape is that of trap $j$ with probability $\lambda_j/\sum_i\lambda_i$, where the sum runs over the occupied traps. This is a priority queue with a probabilistic selection, as in the original model \cite{barabasi2005}, and $W/k_BT$ controls how strictly the priorities are followed. The shallowest occupied trap is the most likely to lose its atom, and for $W\gg k_BT$ it does so in most events. The mean is again $L$, most atoms leave at $\tau=1$, and $P(\tau)\sim\tau^{-1}$ up to a cutoff [Fig.~\ref{fig:results}(c)]. This queue is generated by the heat bath and the constant number of atoms. The atoms compete in event time because the other atoms set the clock. A fraction $P(1)$ above the value $1/L$ of random removal is therefore evidence of an order of removal, and not of its origin.

The depths provide the second test, valid for both clocks. Under independent escape the law requires $W\gg k_BT$, and $P(\tau)$ changes with $W$ [Fig.~\ref{fig:results}(c)]. In the ideal queue only the order of the depths matters, and $P(\tau)$ is invariant under any change that preserves it. The equivalent tests for human activity require the waiting time of each task and the length of the list. Interevent times alone are not sufficient.

The occupation $n_j$ of the traps has an edge in both cases [Fig.~\ref{fig:results}(d)]. In the queue, for large $M$ at fixed $\rho=L/M$, the balance between loading and random removals gives a uniform occupation up to a sharp edge $j_F$,
\begin{equation}
n_j\simeq\frac{\rho M}{j_F}\ \ (j<j_F)\ ,\quad \frac{j_F}{M}=1-p(1-\rho)\ .
\label{eq:step}
\end{equation}
Under independent escape with replacement, the balance between loading and escape gives
\begin{equation}
n_j\simeq\frac{1}{1+\lambda_j/a}\ ,
\label{eq:fermi}
\end{equation}
where $a$ is set by $\sum_jn_j=L$. This is a Fermi-Dirac function of the depth, with an edge of width $k_BT$. What is specific to the queue is the dependence on $p$, with a plateau below one and a displaced edge.

\textit{Release of the atoms.---}The queue relies on the shallowest occupied trap releasing its atom first. An atom leaves when its trap, of initial depth $U$, is lowered to a depth $U^*=sU$ that fluctuates between cycles. The order of release is the order of $s$. If $\sigma$ is the standard deviation of $\ln s$ at fixed $U$ and $\Delta$ is the difference of $\langle\ln s\rangle$ between the shallowest and the deepest traps, the number of traps that can be told apart is
\begin{equation}
M_{\rm eff}=\frac{\Delta}{\sigma}\ ,
\label{eq:meff}
\end{equation}
and the queue requires $M_{\rm eff}\gg1$.

Unequal depths are not sufficient. We estimate the release of a thermal atom in the harmonic approximation. When the trap is lowered slowly by a factor $s$, the energy $E$ of the atom decreases as $\sqrt{s}$ and the atom escapes at $s=(E/U)^2$. Then $\sigma=1.26$ at any temperature and $\Delta$ is twice the logarithm of the ratio of depths. With depths spanning a factor of ten, $M_{\rm eff}\approx4$.

\begin{figure}
\includegraphics[width=\columnwidth]{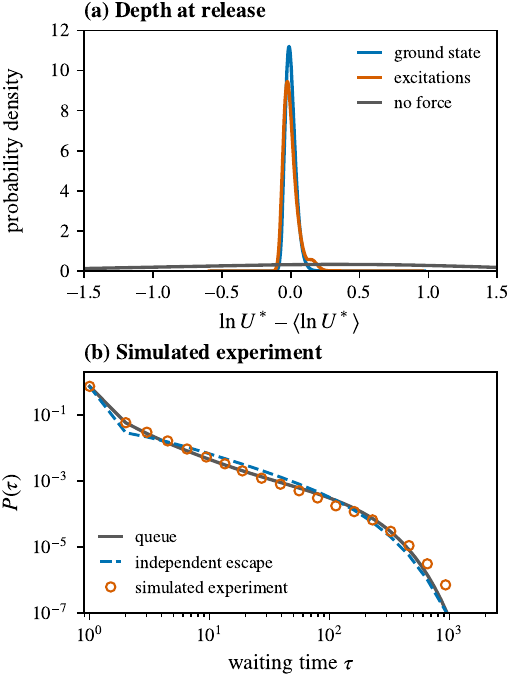}
\caption{Release of $^{87}$Rb atoms. (a) Distribution of the depth at release $U^*$. Blue and orange: with a magnetic force (gradient $3$~T/m), from the Schr\"odinger equation, for atoms in the ground state and with residual excitations. Gray: without a force, for a thermal atom in a harmonic trap. (b) Waiting-time distribution in a simulated experiment of $10^5$ cycles with $M=1000$, $L=10$ and $p=0.96$ (symbols), exact result for the queue with $p_{\rm eff}=0.915$ (solid), and independent escape in event time with the closest width, $W/k_BT=14$ (dashed).}
\label{fig:release}
\end{figure}

A uniform force $F$ perpendicular to the beams, such as gravity, restores the order. Each trap releases its atom when it no longer supports it against the force, at a depth close to $FW_0\sqrt{e}/2$, where $W_0$ is the beam waist. This depth is the same for all traps, $\Delta$ is the logarithm of the ratio of depths, and $\sigma$ is set by quantum motion. Atoms in different traps do not interact, and the release is a one-atom problem. We solved the time-dependent Schr\"odinger equation in three dimensions with the potential
\begin{equation}
V(\mathbf{r},t)=-\frac{U(t)}{\beta(z)}\exp\!\left[-\frac{2(x^2+y^2)}{W_0^2\,\beta(z)}\right]-Fx\ ,
\label{eq:tdse}
\end{equation}
where $x$ is the direction of the force, $z$ the direction of the beam, $\beta(z)=1+z^2/z_R^2$ and $z_R$ the Rayleigh length. The depth $U(t)$ decreases exponentially in time, by $10$ $e$-folds per second, and the released atom is absorbed far from the trap. We used $W_0=0.8$~$\mu$m and a wavelength of $0.85$~$\mu$m.

For $^{87}$Rb in the ground state gravity alone gives $\sigma=0.09$ and $M_{\rm eff}=26$. A magnetic-field gradient of $3$~T/m, acting on a moment of one Bohr magneton, gives $\sigma=0.04$ and $M_{\rm eff}=60$ [Fig.~\ref{fig:release}(a)]. The atoms must be cooled close to the ground state, since excited states are released at larger depths. The spread increases slowly with the speed of the ramp, to $0.07$ at $300$ $e$-folds per second.

We then simulated the complete sequence with $M=1000$ and $L=10$. Each atom is lost to the background gas with probability $0.003$ per cycle, which together with the expelled pairs gives $p=0.96$. On average $0.05$ additional atoms arrive before the stream is closed. Fluorescence images heat the atoms and require deep traps. They are taken between ramps, with the depths restored and the gradient off, and are followed by cooling. The last image gives the occupied traps. The depths are lowered to the expected release of the shallowest one, or further if the next occupied trap is distant, and an image shows whether an atom is missing. Otherwise the ramp is repeated slightly deeper. The depth at release is drawn from the quantum distributions for $3$~T/m and $30$ $e$-folds per second, with mean excitation numbers of $0.05$ (radial) and $0.2$ (axial) and a fluctuation of $2\%$ in the relative depths, which give $M_{\rm eff}=36$.

The simulated experiment is a priority queue with a smaller $p$ [Fig.~\ref{fig:release}(b)]. The main error is the release of two atoms from neighboring traps, in $4\%$ of the ramps. Like a random removal, it empties a deep trap. The waiting times follow the exact solution with $p_{\rm eff}=0.915$, the only fitted parameter, within $0.02$ in the cumulative distribution. The tail, with less than $1\%$ of the waiting times, extends further than the fit. The order is thus preserved for $M\gg M_{\rm eff}$, with the resolution absorbed in $p_{\rm eff}$, which increases from $0.90$ to $0.93$ when the ratio of depths increases from $5$ to $30$.

The inverse-time regime covers about one decade for this array. A power law fitted for $3\leq\tau\leq91$ gives an effective exponent of $1.42\pm0.03$ in experiments of $6000$ cycles, and $1.33$ in the ideal queue. The experiment is therefore a test of the exact distribution and not of $\alpha=1$. Random removal gives $P(1)=0.1$, against $0.74$ in the simulated experiment. Independent escape in event time is closer, but for any $W$ it is rejected with a likelihood ratio of $e^{10}$ after about $400$ waiting times. Traps of depth $1$~mK are lowered to the release depth, $1.3$~$\mu$K, in $0.2$~s. With about $1$~s for the arrival and $1$~s for two ramps, imaging and cooling, $6000$ cycles take about three hours. The lifetime required in the vacuum is then $670$~s, and lifetimes of $6000$~s have been measured in tweezer arrays \cite{schymik2021}.

The experiment can be built from demonstrated techniques: loading of at most one atom per trap \cite{schlosser2001}, arrays of thousands of traps reloaded without disturbing the stored atoms \cite{chiu2025,li2026}, lowering of the depth to release single atoms \cite{tuchendler2008}, and ordered release by a force, from the levels of one trap \cite{serwane2011} and in an array \cite{jain2026}. The step to be developed is their combination in one cycle, with the stored atoms cooled close to the ground state after each loading.

In conclusion, heterogeneous rates do not unify the systems that exhibit the inverse-time law. The priority queue of trapped atoms is a counterexample. The inverse-time law is common to different classes of dynamics, and one array of trapped atoms realizes two of them: independent escape with heterogeneous rates, and the priority queue. The class is identified by the response to the number of atoms in laboratory time and to the depths of the traps.

\textit{AI Use Disclosure.---}Claude Opus 5.5 (Anthropic), used through Claude Code, assisted in the derivation and checking of equations, the writing of the code, the simulations and quantum calculations, the preparation of the figures, the literature search, the revision of the draft, and the drafting of the manuscript. The author defined the question and the argument, directed the work, and takes full responsibility for the content. The exact solutions were checked against independent stochastic simulations, and the quantum calculations were checked for numerical convergence.

\bibliography{refs}

\end{document}